\documentclass[aps,prmaterials,reprint,superscriptaddress,floatfix,nolongbibliography,amsmath,amssymb]{revtex4-2}

\usepackage{graphicx}
\usepackage{array}[=2016-10-06] 
\usepackage[colorlinks=true,allcolors=blue]{hyperref}

\begin{document}

\title{Training data for machine-learned potentials of tungsten borides at extreme conditions}
\author{S.\ Azadi}
\email{sam.azadi@manchester.ac.uk}
\affiliation{Department of Physics and Astronomy, University of Manchester, Oxford Road, Manchester M13 9PL, UK}
\affiliation{Center for Advanced Systems Understanding, Untermarkt 20, D-02826 G\"orlitz, Germany}
\author{T.\ D.\ K\"{u}hne}
\affiliation{Center for Advanced Systems Understanding, Untermarkt 20, D-02826 G\"orlitz, Germany}
\affiliation{Helmholtz Zentrum Dresden-Rossendorf, Bautzner Landstra{\ss}e 400, D-01328 Dresden, Germany}
\affiliation{TU Dresden, Institute of Artificial Intelligence, Chair of Computational System Sciences, N\"othnitzer Stra{\ss}e 46 D-01187 Dresden, Germany}
\author{M.\ S.\ Bahramy}
\affiliation{Department of Physics and Astronomy, University of Manchester, Oxford Road, Manchester M13 9PL, UK}

\begin{abstract}
Tungsten borides are among the most effective neutron shields for compact spherical tokamaks, but neutron capture on $^{10}$B fills them with helium.
We present 1,836 density-functional labels for a machine-learned interatomic potential of tungsten, boron, and helium.
The labels were computed with the PBE functional and Gaussian basis sets.
They cover seven phases, point defects with helium, surfaces, dimers, hot solids and liquids, and liquids at 10000~K and solid density as a model of cascade cores, which are labeled at five electronic temperatures between 300 and 15000~K.
Over this range the forces in the tungsten liquid change by 17\% of their rms value on average, so the electronic temperature has to be an input of the potential.
The precision of 46 hot labels was tested against plane-wave calculations.
The forces agree within a few percent, while the pressure is 2--4~GPa lower.
For tungsten, plane-wave calculations with the same pseudopotential show that this offset is due to the pseudopotential and that the Gaussian basis changes the energy of the dense liquid relative to the solid by 29~meV/atom.
\end{abstract}

\maketitle

\section{Introduction}
\label{sec:intro}

Compact spherical tokamaks leave little room between the plasma and the superconducting central column, so the shield that protects the magnet has to stop fast neutrons and the gamma rays they produce in a thin layer.
Neutronics studies found tungsten borides to be the most effective shield materials among those considered, ahead of tungsten and tungsten carbide, because tungsten slows the neutrons and attenuates the gamma rays while boron absorbs the slow neutrons~\cite{Windsor2018,Windsor2021}.
The same absorption, $^{10}$B$(n,\alpha)^{7}$Li, produces helium.
In a boride shield the production of helium is about three orders of magnitude higher than in tungsten or tungsten carbide~\cite{Windsor2022}.
When WB and the boron-deficient diboride WB$_{2-x}$ (formerly W$_2$B$_5$) were irradiated with helium ions, both lattices swelled anisotropically, WB$_{2-x}$ more than WB, and WB$_{2-x}$ was partly amorphized at 300~$^\circ$C, while WB stayed crystalline~\cite{Zagyva2026}.
Whether a shield survives the lifetime of a plant therefore depends on how helium is trapped, how it clusters into bubbles, and how it interacts with the displacement cascades of the neutrons.
These processes involve millions of atoms and nanoseconds, far beyond the reach of density-functional theory (DFT).
Machine-learned interatomic potentials (MLIPs) trained on DFT can reach these scales, but only for configurations that are covered by their training data.

DFT has been applied to tungsten borides at the level of point defects.
Yang and Wirth computed intrinsic defects and hydrogen in six tungsten borides~\cite{YangWirth2022}, the diffusion of intrinsic defects~\cite{YangWirth2024a}, and the solution and diffusion of helium~\cite{YangWirth2024b}.
Their defects were relaxed in static cells near zero temperature.
For tungsten, several MLIPs have been developed, among them Gaussian approximation potentials for defects and radiation damage~\cite{Szlachta2014,Byggmastar2019}.
Helium in tungsten has been described by pair and embedded-atom potentials~\cite{JuslinWirth2013,Tirumala2026} and by a spectral neighbor analysis potential for W--Be--He~\cite{Cusentino2020}.
Tungsten and boron are combined in a tabulated Gaussian approximation potential for the sputtering of W--B surfaces~\cite{Bergero2026}, which was trained on plane-wave PBE data with a fixed Gaussian smearing and contains no helium.
However, none of these potentials describes tungsten, boron, and helium together.

Cascades add a second difficulty.
The core of a cascade is a thermal spike, a region at about solid density that is heated far above the melting point for a few picoseconds.
Its electrons are heated by electronic stopping and by the coupling to the hot ions, and they are far from the ground state~\cite{DuffyRutherford2007,Nordlund2018}.
In tungsten the electronic temperature $T_e$ changes the interatomic forces appreciably~\cite{Recoules2006}, which motivated an embedded-atom potential with $T_e$-dependent parameters~\cite{Khakshouri2008}.
Electronic entropy alone can also drive solid--solid phase transitions in metals, as predicted for iron~\cite{AzadiFe2024}, gold~\cite{AzadiAu2025}, and manganese~\cite{AzadiMn2026} and for all but two of 17 elemental metals, W among them~\cite{AzadiMetals2026}, while pressure often acts against these transitions~\cite{AzadiCompression2026}.
In finite-temperature DFT the labels are the Mermin free energy $F = E - T_e S$ and its derivatives~\cite{Mermin1965}.
MLIPs that take $T_e$ as an input have been built for warm dense matter~\cite{Zhang2020} and for metals over a wide range of temperatures~\cite{Lopanitsyna2021,BenMahmoud2022}.
However, none of the potentials for tungsten-based fusion materials cited above takes $T_e$ as an input.

The precision of the labels is a further issue.
Cross-code verification has shown that modern DFT codes agree closely on the equations of state of elemental crystals~\cite{Lejaeghere2016,Bosoni2024}.
A training set for radiation damage, however, contains distorted, hot, and compressed configurations with forces of 100~eV/\AA\ and more, which are computed at high $T_e$ with semicore pseudopotentials of a 5$d$ metal.
The precision of forces, stresses, and energy differences in such configurations is rarely measured, in particular for Gaussian basis sets.
Since current MLIPs fit their training data to a few meV/atom, the systematic error of the labels can exceed the fitting error, and it should be part of the error budget of a potential.

The dataset presented here for a W--B--He potential covers seven phases near equilibrium, point defects with helium, boron-deficient WB$_{2-x}$, surfaces, dimers, hot solids and liquids, and liquids at 10000~K and solid density with close atomic pairs as a model of cascade cores.
Each configuration of the cascade-core set is labeled at five electronic temperatures, so that a potential can learn $T_e$ as an independent input.
We repeated 46 hot labels with a plane-wave code, and for a W solid and a W liquid we separated the difference into the contributions of the cutoff, the Gaussian basis, and the pseudopotential.
All labels were computed with CP2K~\cite{Kuhne2020}, which can also run MLIPs, so the active learning that follows can stay in one code.

\section{Computational methods}
\label{sec:methods}

\subsection{Electronic structure}
\label{sec:dft}

All labels were computed with CP2K 2026.2 in the Gaussian and plane-wave method~\cite{Lippert1997,VandeVondele2005,Kuhne2020} with the PBE functional~\cite{Perdew1996}.
The cores are represented by the Goedecker--Teter--Hutter (GTH) pseudopotentials optimized for PBE~\cite{Goedecker1996,Hartwigsen1998,Krack2005} from the POTENTIAL\_UZH library of CP2K, with 14 valence electrons for W (5$s^2$5$p^6$5$d^4$6$s^2$), 3 for B, and 2 for He.
The orbitals are expanded in the TZV2P-MOLOPT basis sets~\cite{VandeVondele2007}, and the density is represented on a multigrid with a cutoff of 600~Ry and a relative cutoff of 60~Ry.
We used Fermi--Dirac occupations at the electronic temperature $T_e$ of the label.
Hence the energy label is the Mermin free energy $F$, and the forces and the analytic stress are its derivatives~\cite{Mermin1965}.
The Brillouin zone is sampled on Monkhorst--Pack meshes~\cite{MonkhorstPack1976} with $n_i = \lceil k_d / L_i \rceil$ points along reciprocal vector $i$, where $L_i$ is the length of cell vector $i$.
We let the density $k_d$ decrease with $T_e$, since the smearing of the Fermi surface makes coarser meshes sufficient, and we let the number of empty states grow with $T_e$, so that the highest band stays nearly empty.
The settings are listed in Table~\ref{tab:settings}.
The calculations were done without spin polarization, spin--orbit coupling, or a dispersion correction.
Hence the isolated atoms and the long dimers are not the true atomic limit, and the pairs with He bind by only 3--6~meV.

\begin{table}[t]
\caption{\label{tab:settings}Settings of the production labels and of the sampling runs (molecular dynamics and relaxations). $L_i$ are the lengths of the cell vectors. Sampling runs only generate configurations, and every configuration used is labeled again with the production settings. The dimers of B7 were computed at the $\Gamma$ point and the slabs of B6 with one $k$ point along the surface normal.}
\begin{ruledtabular}
\begin{tabular}{p{0.3\columnwidth}p{0.4\columnwidth}p{0.24\columnwidth}}
Item & Production labels & Sampling \\
\hline
Functional & PBE & PBE \\
Pseudopotentials & GTH-PBE, W $q_v = 14$, B 3, He 2 & same \\
Orbital basis & TZV2P-MOLOPT (W, B, He) & DZVP-MOLOPT \\
Density cutoff / relative cutoff & 600 / 60 Ry & same \\
Screening (EPS\_DEFAULT) & $10^{-12}$ & same \\
Occupations & Fermi--Dirac at $T_e$ of the label & Fermi--Dirac, $T_e = T_\mathrm{ion}$ \\
$k$ points, $n_i = \lceil k_d / L_i \rceil$ & $k_d = 40$ \AA\ ($T_e \le 1000$ K), 30 \AA\ ($\le 3000$ K), 20 \AA\ (above) & $k_d = 15$ \AA\ (MD), 20 \AA\ (relaxations) \\
Empty states per occupied state & 0.3 ($T_e \le 1000$ K), 0.5 ($\le 6000$ K), 1.0 (above) & as production \\
SCF & diagonalization, Broyden mixing, $10^{-8}$ & $10^{-6}$, ASPC extrapolation (MD) \\
Output & $F$, forces, analytic stress, $T_e$ & trajectory, energies \\
\end{tabular}
\end{ruledtabular}
\end{table}

\subsection{Convergence}
\label{sec:convergence}

The settings were converged on rattled and strained cells of six of the seven phases, all except hP6 WB$_2$, and of WB$_2$ with one He atom at 300~K, and on distorted cells of 12--16 atoms at up to 15000~K.
The tests are described in the Supplemental Material~\cite{SM}.
The density cutoff is converged above 400~Ry.
We found that the basis converges most slowly, since the smaller DZVP and TZVP sets change the insertion energy of helium by up to 160~meV relative to TZV2P, while TZV2P for He agrees with four larger He basis sets within about 1\%.
The $k$-point error converges slowly and not monotonically; with the meshes we chose, the errors are about 1~meV/atom, 10~meV/\AA, and 0.4~GPa.
The $\Gamma$ point alone was found to be insufficient even in cells of 100--130 atoms.

\subsection{Configurations}
\label{sec:configs}

The twelve sets are listed in Table~\ref{tab:dataset}.
Sets B1--B3 contain the seven phases W (bcc), $\alpha$-B, W$_2$B ($I4/mcm$), $\alpha$-WB ($I4_1/amd$), $\beta$-WB ($Cmcm$), and WB$_2$ in the observed hP12 structure and in the ReB$_2$-type hP6 structure.
They were computed in cells of 12--16 atoms, with equations of state (B1), random strains (B2), and random thermal displacements labeled at $T_e$ equal to the displacement temperature (B3).
In set B4 we included 26 point defects in cells of 47--73 atoms, among them vacancies and interstitials of W and WB$_2$ and helium at interstitial and vacancy sites in W and in the borides.
Each defect was relaxed with the sampling settings of Table~\ref{tab:settings}, and frames along the relaxation path and rattled copies of the final structure were labeled.
Sets B5--B8 hold boron-deficient WB$_{2-x}$, surfaces, the dimers of all six pairs with the isolated atoms, and single pairs pushed together in W and WB$_2$ cells.
Only a few arrangements of the vacancies are sampled in the WB$_{2-x}$ configurations.
The defects, surfaces, and distances are listed in the Supplemental Material~\cite{SM}.

The hot sets were generated by ab initio molecular dynamics (AIMD) with the sampling settings in the canonical ensemble, in cells of 48--72 atoms.
Set C1 is made up of frames of W, the three borides, and WB$_2$ with two He atoms between 1500 and 5000~K.
Set C2 holds frames of the four 1500~K runs without helium that were labeled at $T_e = 6000$ and 10000~K, that is, hot electrons on cool ions.
Set D holds frames of liquids at 10000~K and solid density and configurations in which one atom of a frame was pushed towards a neighbor.
Each of its 140 configurations is labeled at $T_e = 300$, 3000, 6000, 10000, and 15000~K.
We use these liquids as a model of cascade cores, not as a simulation of cascades.
Set C3 holds frames of liquids at 4000 and 5000~K, which were started from 10000~K frames (Sec.~\ref{sec:dataset}).
The thermostat, the time steps, and the selection of the frames are given in the Supplemental Material~\cite{SM}.

\subsection{Acceptance of labels}

A label was kept if the self-consistent field converged to $10^{-8}$ and the forces summed to less than 0.1~eV/\AA.
All labels passed except one W--He dimer at a large separation, which is left out.
The free energy $F$, the forces, the stress (except for set B7), $T_e$, the ionic temperature of the AIMD frames, the source run, and the code version are stored with each label in extended XYZ format.

\subsection{Plane-wave cross-check}
\label{sec:qe}

We repeated 46 labels with Quantum ESPRESSO (QE) 7.4~\cite{Giannozzi2009,Giannozzi2017} and the PseudoDojo nc-sr-05 PBE standard norm-conserving pseudopotentials~\cite{vanSetten2018,Hamann2013}, which have the same valence electrons as the GTH potentials.
The cutoffs were 90~Ry for the wave functions and 360~Ry for the density, and the cells, $T_e$, the number of bands, and the $k$-point meshes were taken from the CP2K labels.
The sample is made up of the five 10000~K liquids of set D at all five values of $T_e$, eight pushed pairs, three further frames at 10000~K, and ten hot solids and liquids of sets C1--C3.
We compared the forces, the pressure $P = \mathrm{tr}\,\sigma/3$, the traceless part of the stress, the energies after subtraction of one constant per element, the change of $F$ and of the forces with $T_e$, and the energy differences between configurations of the same composition.

To find the source of the differences, a W solid and a W liquid in the same 54-atom cell were recomputed at $T_e = 6000$~K.
The solid is a frame of set C2 from the 1500~K run of W, and the liquid is a frame of set D from the 10000~K run of W.
QE was run at 120 and 150~Ry, and CP2K at a density cutoff of 1200~Ry and with the correlation-consistent ccGRB-T and ccGRB-Q basis sets made for the same GTH potentials~\cite{YeBerkelbach2022}, which have 51 and 87 functions per W atom against 42 for TZV2P.
Both labels were also recomputed with QE and CP2K's own W potential, GTH-PBE-q14, at 200 and 250~Ry, written in the Hartwigsen--Goedecker--Hutter format that QE reads.
These runs give the plane-wave limit of the CP2K Hamiltonian and hence separate the error of the Gaussian basis from the difference between the pseudopotentials.

\section{Results and discussion}
\label{sec:results}

\subsection{Reference phases}
\label{sec:phases}

The relaxed phases are compared with plane-wave PBE databases and experiment in Table~\ref{tab:phases}.
We find the CP2K volumes 0.5--1.2\% smaller than those of Alexandria~\cite{Schmidt2023} and the lattice parameters within 1\% of experiment.
The formation energies are 13--22~meV/atom more negative than those of the Materials Project~\cite{Jain2013} for every boride listed there.
They are also 8--21~meV/atom more negative than those of Alexandria, except for hP12 WB$_2$, for which ours is 16~meV/atom less negative.
Hence the two databases disagree on hP12 WB$_2$, by 34~meV/atom, while they agree within 5~meV/atom for the other borides listed in both.
We obtain an energy of hP6 WB$_2$ relative to hP12 of $-$29.3~meV/atom, against +5.1~meV/atom from the Alexandria entries and $-$28.5~meV/atom from the Alexandria hP6 entry and the Materials Project hP12 entry.
This value changes by less than 1~meV/atom when the database cells, other $k$-point meshes, other smearing and mixing, or the GTH potentials of Krack in the older GTH\_POTENTIALS file of CP2K are used.
Hence PBE favors the hP6 structure for the ideal stoichiometric lattice, and both polymorphs are included in the dataset.
The real material is boron deficient, which set B5 begins to address.

The pressure from the stress labels follows $-dE/dV$ of Birch--Murnaghan fits~\cite{Birch1947} to the equations of state within 5~GPa rms for the W-containing phases at pressures up to 259~GPa; this checks the sign and the units of the stress labels.
The fits give bulk moduli of 297~GPa for W, against 314~GPa from the elastic constants~\cite{Featherston1963}, and of 347 and 334~GPa for $\alpha$-WB and $\beta$-WB, against 381(3) and 341(5)~GPa measured~\cite{Lei2018}.
These values are only approximate, since each volume carries its own 300~K displacements and the fits scatter by 10--22~meV/atom.
We did not check the dynamical stability of $I4/mcm$ W$_2$B.

\begin{table*}[t]
\caption{\label{tab:phases}Relaxed reference phases, computed with the production basis sets, cutoffs, and $k$-point density but with Marzari--Vanderbilt smearing of 0.1~eV. Lattice parameters $a$ and $c$, volume per atom relative to the Alexandria PBE entry~\cite{Schmidt2023}, lattice parameters relative to room-temperature experiment~\cite{Havinga1972,Frotscher2007}, formation energy $E_f$ against bcc W and $\alpha$-B from this work, Alexandria, and the Materials Project (GGA)~\cite{Jain2013}, and the distance $E_\mathrm{hull}$ from the convex hull of this work.}
\begin{ruledtabular}
\begin{tabular}{llcccrrrr}
Phase & Space group & $a$, $c$ (\AA) & $\Delta V/V$ & $\Delta a/a$, $\Delta c/c$ (expt.) & \multicolumn{3}{c}{$E_f$ (meV/atom)} & $E_\mathrm{hull}$ \\
 & & & (Alexandria) & & This work & Alex. & MP & (meV/atom) \\
\hline
W & $Im\bar{3}m$ & 3.1769 & $-$0.81\% & +0.37\% & 0.0 & 0.0 & -- & 0 \\
$\alpha$-B & $R\bar{3}m$ & 4.8928, 12.5211 & $-$0.54\% & -- & 0.0 & 0.0 & -- & 0 \\
W$_2$B & $I4/mcm$ & 5.5685, 4.7776 & $-$1.15\% & +0.01\%, +0.71\% & $-$274.6 & $-$266.2 & $-$261.9 & 0 \\
$\alpha$-WB & $I4_1/amd$ & 3.1383, 16.9182 & $-$1.21\% & +0.75\%, $-$0.07\% & $-$389.5 & $-$368.7 & $-$367.7 & 0 \\
$\beta$-WB & $Cmcm$ & 3.1727, 8.4823, 3.0974 & $-$1.23\% & -- & $-$375.4 & $-$355.7 & $-$356.2 & 14 \\
WB$_2$ hP12 & $P6_3/mmc$ & 3.0120, 14.0157 & $-$0.92\% & +0.86\%, +0.86\% & $-$350.6 & $-$366.5 & $-$332.9 & 29 \\
WB$_2$ hP6 & $P6_3/mmc$ & 2.9244, 7.7384 & $-$1.05\% & -- & $-$379.9 & $-$361.4 & -- & 0 \\
\end{tabular}
\end{ruledtabular}
\end{table*}

\subsection{Helium and defects}
\label{sec:helium}

For He at the tetrahedral site of W, relaxed in a 54-atom cell, we find a formation energy of 6.08~eV, which is 1\% below the plane-wave PBE value of 6.16~eV~\cite{BecquartDomain2006}.
A counterpoise correction and the larger ccGRB-Q basis for He change it by at most 0.02~eV.
At the unrelaxed tetrahedral site of a 16-atom cell, CP2K and QE differ by 1\%, and the octahedral site is found higher in energy by both codes.
Hence the difference from the published value is of the size of the difference between the codes.
In the relaxations of set B4, He stays at the tetrahedral site of W and at the center of a W vacancy.
In WB$_2$, He placed in either of the two voids of the structure moves to the same site.
These sites and the energies of the B vacancies of WB$_2$, which are given in the Supplemental Material~\cite{SM}, were obtained from structures relaxed with the sampling settings.
They serve as checks of the data, not as converged defect energies, which would need relaxations with the production settings.

\subsection{Composition of the dataset}
\label{sec:dataset}

\begin{table*}[t]
\caption{\label{tab:dataset}The twelve sets of the dataset. Configurations are distinct atomic structures of each set, and the 40 configurations of C2 are frames of C1, so the dataset holds 1,196 distinct structures. A configuration of sets C2 and D carries one label per electronic temperature $T_e$. $T_\mathrm{ion}$ is the temperature of the atomic configuration (the AIMD temperature or the temperature of the random displacements). A range is followed by the number of values. The last two columns give the largest atomic force and the largest absolute pressure in the set.}
\begin{ruledtabular}
\begin{tabular}{l>{\raggedright\arraybackslash}p{4.6cm}rrrllrr}
Set & Content & Config. & Labels & Atoms & $T_\mathrm{ion}$ (K) & $T_e$ (K) & $\max|\mathbf{F}_i|$ (eV/\AA) & $\max|P|$ (GPa) \\
\hline
B1 & equations of state, $V/V_0 = 0.70$--1.15, 7 phases & 70 & 70 & 960 & 300 & 300 & 10.6 & 259 \\
B2 & random strains up to 5\%, 7 phases & 84 & 84 & 1,152 & 300 & 300 & 12.3 & 39 \\
B3 & thermal displacements, 300--3000 K, 7 phases & 140 & 140 & 1,920 & 300--3000 (4) & 300--3000 (4) & 52.9 & 51 \\
B4 & 26 point defects with He, relaxation paths and rattles & 156 & 156 & 8,604 & 300 & 300 & 13.6 & 10 \\
B5 & boron-deficient WB$_{2-x}$, 1--4 B vacancies, some with He & 60 & 60 & 4,555 & 300 & 300 & 7.0 & 7 \\
B6 & surfaces of W, WB$_2$, WB, and W$_2$B & 30 & 30 & 1,320 & 300 & 300 & 4.7 & 4 \\
B7 & dimers of all six pairs and isolated atoms & 86 & 86 & 169 & -- & 300 & 1875.2 & -- \\
B8 & one pair pushed to 0.9--2.4~\AA\ in W and WB$_2$ cells & 30 & 30 & 1,560 & 300 & 300 & 193.1 & 22 \\
C1 & AIMD frames, hot solids (no melting) & 300 & 300 & 16,700 & 1500--5000 (5) & 1500--5000 (5) & 16.3 & 21 \\
C2 & C1 frames at 1500~K with hot electrons & 40 & 80 & 4,440 & 1500 & 6000, 10000 & 7.1 & 20 \\
C3 & AIMD frames, liquids & 100 & 100 & 5,550 & 4000, 5000 & 4000, 5000 & 17.2 & 35 \\
D & AIMD frames of 10000~K liquids at solid density, 40 with one pair pushed to 0.9--2.0~\AA & 140 & 700 & 38,080 & 10000 & 300--15000 (5) & 115.1 & 113 \\
\hline
Total & & 1,236 & 1,836 & 85,010 & & & & \\
\end{tabular}
\end{ruledtabular}
\end{table*}

\begin{figure*}[t]
\includegraphics[width=\textwidth]{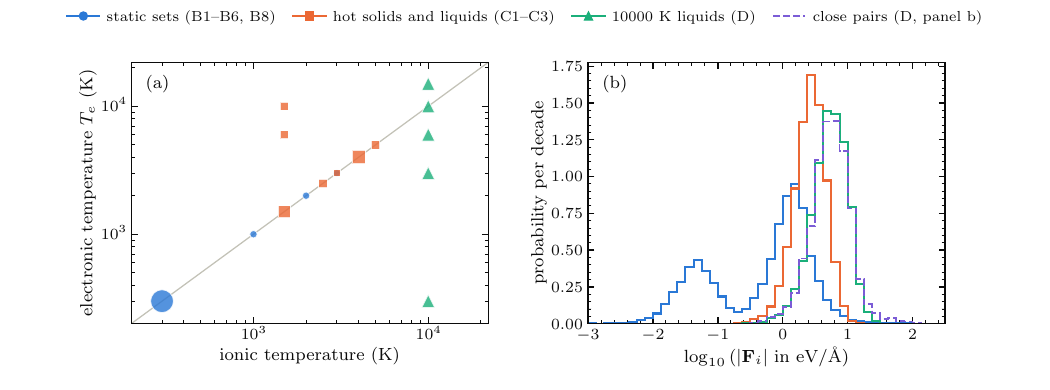}
\caption{\label{fig:map}Coverage of the dataset. (a) Ionic temperature against electronic temperature of the labels. The area of a symbol grows with the number of labels at that point. (b) Distribution of the magnitude of the atomic forces in each group, per decade of $|\mathbf{F}_i|$. The close pairs are the pushed configurations of set D, and the dimers of B7 are not shown in either panel.}
\end{figure*}

The dataset holds 1,836 labels with 85,010 atoms for 1,196 distinct structures (Table~\ref{tab:dataset}), and 900 of the labels are at $T_e \ge 3000$~K.
The coverage of the plane of ionic and electronic temperature is shown in Fig.~\ref{fig:map}(a).
The static sets B1--B6 and B8 lie on the diagonal up to 3000~K, and the AIMD frames of C1 and C3 lie on it between 1500 and 5000~K.
Sets C2 and D lie off the diagonal, with hot electrons on cool ions in C2 and electronic temperatures from 300 to 15000~K on 10000~K ions in D.
The atomic forces span five orders of magnitude [Fig.~\ref{fig:map}(b)].
They reach 29~eV/\AA\ in the 10000~K liquids, and the pushed pairs of set D lie up to 34~eV above their unpushed frames.
Forces above 60~eV/\AA\ are found only among the dimers of B7 and the pushed pairs of B8 and D~\cite{SM}.
These labels lie far outside the bulk data, and we recommend a cap or a low weight for them in a fit.

The production energies of the AIMD frames lie below the sampling energies by an offset whose standard deviation over the frames of a run is at most 1.7~meV/atom, and the forces differ by 1--4\% of the rms force~\cite{SM}.
We conclude that the frames sampled with the cheaper settings are representative of the production surface.

The C1 runs meant to sample the liquid near melting did not melt.
W at 5000~K and the borides at 4000~K stayed crystalline for 1.5~ps in cells expanded by 5\%, as small periodic cells without a free surface allow.
Runs at the same temperatures that were started from 10000~K liquid frames (set C3) stayed liquid, and their mean square displacements grow linearly in time.
Hence the dataset contains hot and superheated solids (C1), liquids at 4000--5000~K (C3), and liquids at 10000~K and solid density (D).
In WB$_2$ at 1500~K the two He atoms met within a fraction of a picosecond and stayed paired next to a B atom.

\subsection{Electronic temperature}
\label{sec:te}

\begin{figure*}[t]
\includegraphics[width=\textwidth]{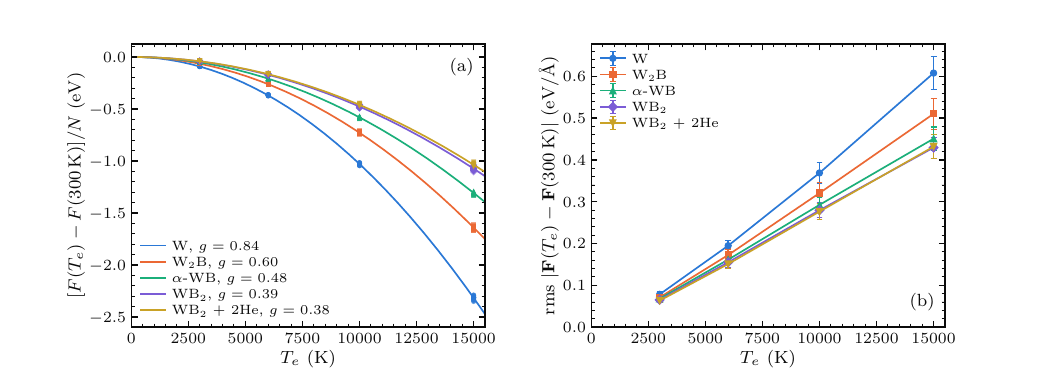}
\caption{\label{fig:te}Effect of the electronic temperature on the 10000~K liquids of set D. (a) Change of the free energy per atom with the electronic temperature for the 20 unpushed frames of each liquid (symbols) and the Sommerfeld form $-(\pi^2/6)\,g\,k_B^2(T_e^2 - T_0^2)$ with $T_0 = 300$~K fitted to them (lines), with the density of states $g$ at the Fermi level in states/eV/atom. (b) Root-mean-square change of the force components from $T_e = 300$~K, mean and standard deviation over the 20 frames.}
\end{figure*}

We find that the free energy decreases monotonically with $T_e$ in every configuration.
In the 10000~K liquids, $F(T_e) - F(300~\mathrm{K})$ is described by the Sommerfeld form to 1.8\% rms up to 15000~K, as shown in Fig.~\ref{fig:te}(a).
The fitted density of states $g$ at the Fermi level decreases with the boron content, from 0.84~states/eV/atom for W to 0.39~states/eV/atom for WB$_2$, and two He atoms in WB$_2$ lower it per atom only by dilution.
Between 300 and 15000~K the forces in the W liquid change on average by 17\% of the rms force [Fig.~\ref{fig:te}(b)], and at 10000~K those in the 1500~K solids of set C2 change on average by 0.15--0.36~eV/\AA\ rms in the four phases.
Between 300 and 10000~K, the energy needed to push a pair together changes by less than 1~eV, or at most 7\% for the pushes that cost more than 2~eV, while the forces in the W liquid change on average by 10\%.
Hence the short-range repulsion depends less on $T_e$ than the forces in the liquid.
A potential for cascade cores therefore needs $T_e$ as an input, and the Sommerfeld form suggests a natural baseline for the electronic free energy.

\subsection{Comparison with plane-wave calculations}
\label{sec:codes}

\begin{table*}[t]
\caption{\label{tab:codes}CP2K against Quantum ESPRESSO (PseudoDojo, 90~Ry) on the 46 labels of the cross-check, by kind of configuration. Force difference rms over all components (meV/\AA) and relative to the rms force (range over the labels), pressure difference $P_\mathrm{CP2K} - P_\mathrm{QE}$ (mean and range, GPa), and the largest difference of a traceless stress component (GPa).}
\begin{ruledtabular}
\begin{tabular}{lrrrrr}
Configurations & Labels & $\Delta F$ rms & $\Delta F / F$ (\%) & $\Delta P$ & Shear \\
\hline
hot solids & 6 & 30 & 1.4--2.5 & $-$2.3 ($-$2.4 to $-$2.3) & 0.18 \\
4000--5000 K liquids & 4 & 51 & 2.1--2.7 & $-$2.2 ($-$2.5 to $-$2.0) & 0.12 \\
10000 K liquids & 28 & 112 & 2.5--3.6 & $-$3.1 ($-$3.5 to $-$2.9) & 0.35 \\
close pairs & 8 & 280 & 2.3--5.2 & $-$3.5 ($-$4.0 to $-$3.1) & 0.63 \\
\hline
all & 46 & 150 & 1.4--5.2 & $-$3.0 ($-$4.0 to $-$2.0) & 0.63 \\
\end{tabular}
\end{ruledtabular}
\end{table*}

\begin{figure*}[t]
\includegraphics[width=\textwidth]{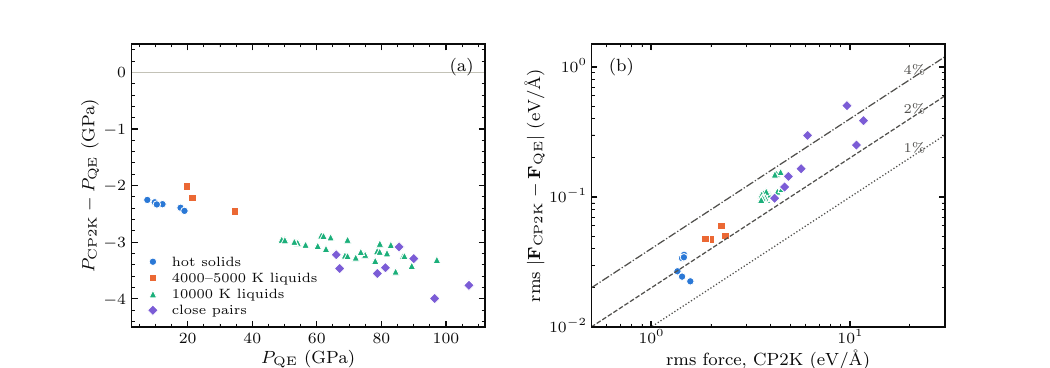}
\caption{\label{fig:codes}Comparison of CP2K with QE (PseudoDojo, 90~Ry) on the 46 labels of the cross-check. (a) Pressure difference against the plane-wave pressure. (b) Root-mean-square force difference against the rms force, with lines at 1, 2, and 4\% of the force.}
\end{figure*}

The comparison of CP2K with QE is summarized in Table~\ref{tab:codes} and Fig.~\ref{fig:codes}.
The forces differ by a few percent of the rms force, and the relative difference grows from the hot solids to the 10000~K liquids and the close pairs.
We find the pressure of CP2K lower than the plane-wave pressure in every label, by 2--4~GPa.
The offset grows with the pressure [Fig.~\ref{fig:codes}(a)], but it is isotropic, since the traceless parts of the stress agree much better.
After subtraction of one constant per element, the energies agree to 9~meV/atom rms, and the residual depends on the structure.
At the same cell and $T_e$, CP2K places the 10000~K liquid 8--14~meV/atom less far above the hot solid than QE does, which is at most 1\% of the energy between them.
The change of $F$ with $T_e$ agrees within 0.6\%, and the change of the forces with $T_e$ within 15~meV/\AA\ rms.
The energies of the pushed pairs agree within 1\% for He--B and He--He and within 7\% for W--W, and CP2K gives the lower energy for every push except those of the He pairs.

Apart from the He pairs, all differences point in the same direction; the plane-wave energy rises more steeply when atoms are pressed together, which gives larger forces at close contact, a higher pressure, and a dense liquid higher above the solid.
We therefore locate the difference in the short-range repulsion, where it is largest between W atoms.

\subsection{Basis, cutoff, and pseudopotential}
\label{sec:basis}

\begin{table*}[t]
\caption{\label{tab:cutoff}Basis, cutoff, and potential test on one W solid and one W liquid label (54 atoms, same cell, $V = 16.03$~\AA$^3$/atom, $T_e = 6000$~K). $\Delta E$, $\Delta P$, and $\Delta F$ are changes against the reference run of the same code and potential (QE PseudoDojo 90~Ry, QE GTH 250~Ry, and CP2K TZV2P 600~Ry), in meV/atom, GPa, and meV/\AA\ rms. $P$ is the pressure of the run, and the last two columns give $\Delta E_{sl} = [E(\mathrm{solid}) - E(\mathrm{liquid})]/N$ and its difference $\delta_{sl}$ from QE PseudoDojo at 150~Ry. The ccGRB-Q runs gave energies only (dashes).}
\begin{ruledtabular}
\setlength{\tabcolsep}{3.2pt}
\begin{tabular}{lrrrrrrrrrr}
 & \multicolumn{4}{c}{Solid} & \multicolumn{4}{c}{Liquid} & & \\
\cline{2-5}\cline{6-9}
Run & $\Delta E$ & $P$ & $\Delta P$ & $\Delta F$ & $\Delta E$ & $P$ & $\Delta P$ & $\Delta F$ & $\Delta E_{sl}$ & $\delta_{sl}$ \\
\hline
QE PseudoDojo 90 Ry & +0.00 & 10.43 & +0.00 & 0.0 & +0.00 & 53.05 & +0.00 & 0.0 & $-$1480.4 & $-$1.7 \\
QE PseudoDojo 120 Ry & $-$1.57 & 10.35 & $-$0.09 & 1.2 & $-$2.79 & 52.88 & $-$0.18 & 7.2 & $-$1479.2 & $-$0.5 \\
QE PseudoDojo 150 Ry & $-$2.39 & 10.36 & $-$0.07 & 1.6 & $-$4.12 & 52.91 & $-$0.14 & 10.0 & $-$1478.7 & +0.0 \\
QE GTH 200 Ry & +0.33 & 7.98 & $-$0.01 & 0.0 & +0.33 & 48.84 & $-$0.01 & 0.1 & $-$1439.4 & +39.2 \\
QE GTH 250 Ry & +0.00 & 7.99 & +0.00 & 0.0 & +0.00 & 48.85 & +0.00 & 0.0 & $-$1439.4 & +39.2 \\
\hline
CP2K TZV2P 600 Ry & +0.00 & 8.10 & +0.00 & 0.0 & +0.00 & 50.06 & +0.00 & 0.0 & $-$1468.3 & +10.3 \\
CP2K TZV2P 1200 Ry & 0.00 & 8.10 & +0.00 & 0.1 & 0.00 & 50.06 & +0.00 & 0.1 & $-$1468.3 & +10.3 \\
CP2K ccGRB-T 600 Ry & +64.3 & 8.56 & +0.46 & 16.3 & +43.1 & 49.59 & $-$0.47 & 88.5 & $-$1447.2 & +31.5 \\
CP2K ccGRB-Q 600 Ry & $-$1.97 & -- & -- & -- & $-$33.2 & -- & -- & -- & $-$1437.0 & +41.6 \\
\end{tabular}
\end{ruledtabular}
\end{table*}

\begin{figure*}[t]
\includegraphics[width=\textwidth]{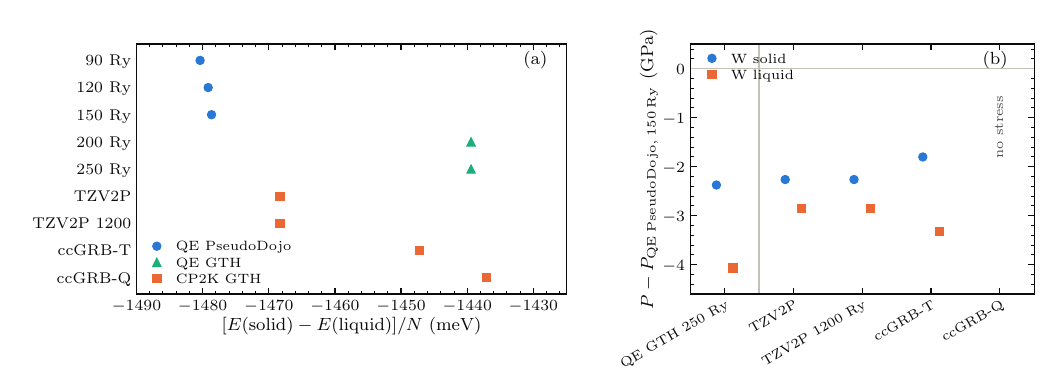}
\caption{\label{fig:basis}W solid and liquid in the same cell at $T_e = 6000$~K. (a) Energy of the solid relative to the liquid for each code, potential, basis, and cutoff. (b) Pressure relative to QE with PseudoDojo at 150~Ry, for QE with the GTH potential and for CP2K. The ccGRB-Q runs gave energies only.}
\end{figure*}

The parts of the calculation that cause the differences are identified in Table~\ref{tab:cutoff} and Fig.~\ref{fig:basis}.
The plane-wave reference is converged, since raising the cutoff of QE from 90 to 150~Ry changes the pressures and the energy of the solid relative to the liquid only slightly.
The density grid of CP2K is converged as well.
Hence the cutoffs account for only a small part of the differences between the codes.

The Gaussian basis behaves differently.
The ccGRB-T set lies above TZV2P in the variational total energy, and its forces lie further from those of QE with PseudoDojo.
The larger ccGRB-Q set lies 2~meV/atom below TZV2P in the solid but 33~meV/atom below it in the liquid.
Hence ccGRB-Q lowers the energy of the dense liquid much more than that of the solid.
With ccGRB-Q the energy of the solid relative to the liquid moves away from the value of QE with PseudoDojo, and the difference between the codes grows from 12 to 43~meV/atom.
A larger Gaussian basis thus takes CP2K further from QE with PseudoDojo.

This is resolved by QE with CP2K's own GTH potential, which gives the plane-wave limit of the CP2K Hamiltonian and is converged at 200~Ry.
Against this limit, we find every Gaussian set 66--142~meV/atom too high in the total energy.
What matters for the labels is how this offset changes between configurations.
For TZV2P it changes the energy of the solid relative to the liquid by 29~meV/atom, or 2\%, the pressure of the liquid by 1.2~GPa, and the forces of the liquid by 111~meV/\AA\ rms.
The offset of ccGRB-Q is nearly uniform, and its energy of the solid relative to the liquid differs from the plane-wave limit by only +2.4~meV/atom.
The ccGRB-T set gives forces closer to the plane-wave limit than TZV2P, despite its higher total energy.
In QE, the two pseudopotentials differ by 39~meV/atom in the energy of the solid relative to the liquid, and the GTH potential gives a pressure lower by 2.4 (solid) and 4.1~GPa (liquid).

The difference between the codes is the sum of these two parts; in the energy of the solid relative to the liquid, the 10~meV/atom between CP2K and QE at 150~Ry are the sum of a basis error of $-$29~meV/atom and a difference of the pseudopotentials of +39~meV/atom.
In the pressure, the pseudopotentials contribute $-$2.4 and $-$4.1~GPa and the basis +0.1 and +1.2~GPa for the solid and the liquid.
We conclude that the pressure offset of CP2K in W comes from the pseudopotential, while the Gaussian basis raises the pressure of the liquid by 1.2~GPa.
The small difference of 12~meV/atom in the energy of the solid relative to the liquid at the production settings is therefore a partial cancellation between the basis error and a larger difference of the pseudopotentials.
This also explains why ccGRB-T appeared worse than TZV2P in the comparison with PseudoDojo, since the basis error of TZV2P partly cancels that difference.

\subsection{Error budget of the labels}
\label{sec:budget}

The cross-checks give an error budget of the labels, which grows from the hot solids to the dense 10000~K liquids and the close pairs (Table~\ref{tab:codes}).
The numerical settings ($k$ points, cutoffs, and empty states) contribute about 1~meV/atom, 10~meV/\AA, and 0.4~GPa everywhere.
In the test on W, TZV2P lies 70 and 99~meV/atom above the plane-wave limit in the solid and in the liquid.
Hence the basis changes the energy of the dense liquid relative to the solid by 29~meV/atom, and it changes the pressure of the liquid by 1.2~GPa and its forces by 111~meV/\AA\ rms.
The W pseudopotential matters more, and we cannot decide from our calculations whether GTH-PBE-q14 or PseudoDojo is closer to all-electron PBE at these densities.
The potentials and basis sets of B and He were not tested in this way.
A potential trained on the labels inherits the GTH Hamiltonian, and the difference between the pseudopotentials belongs to its stated uncertainty.
A pressure offset of 2.3~GPa, as in the W solid, shifts the equilibrium volume by about 0.8\% for a bulk modulus of 300~GPa.
The dependence of $F$ on $T_e$, on the other hand, agrees within 1\% between the codes.
Hence we recommend that a potential trained on these labels either weight the hot dense configurations by their label uncertainty or carry this uncertainty as a systematic error of its predictions for cascade cores.
The pressure offset belongs in the error bar of any predicted swelling.

\section{Conclusion}
\label{sec:conclusions}

In conclusion, we have computed 1,836 DFT labels for tungsten borides with helium, from equations of state and point defects to liquids at 10000~K and solid density, which have been labeled at five electronic temperatures.
In the W liquid the forces change with $T_e$ by 17\% of their rms value on average, and the free energy of the hot liquids follows the Sommerfeld form, so a potential for cascade cores needs $T_e$ as an input.
In tests of 46 hot labels against plane-wave calculations, the forces agree within a few percent and the pressure of CP2K is 2--4~GPa lower, which we have traced to the pseudopotential for W, while the Gaussian basis changes the energy of the dense W liquid relative to the solid by 29~meV/atom.
These errors set the accuracy that a potential trained on the labels can claim.
Lithium, which the capture on $^{10}$B produces together with helium, and the boron-rich boride WB$_4$ are to be added in a later version of the dataset.

\begin{acknowledgments}
S.A, and M.S.B acknowledge the support of the Leverhulme Trust under the grant agreement RPG-2023-253. S. Azadi and T.D. K\"{u}hne acknowledge the computing time provided to them on the high-performance computers Noctua2 at the NHR Center in Paderborn (PC2).

\end{acknowledgments}

\section*{Data availability}
The data that support the findings of this article are available from the author upon reasonable request.

\bibliography{references}

@article{Windsor2018,
  author = {Windsor, C. G. and Marshall, J. M. and Morgan, J. G. and Fair, J. and Smith, G. D. W. and Rajczyk-Wryk, A. and Tarrag{\'o}, J. M.},
  title = {Design of cemented tungsten carbide and boride-containing shields for a fusion power plant},
  journal = {Nucl. Fusion}, volume = {58}, pages = {076014}, year = {2018}, doi = {10.1088/1741-4326/aabdb0}}

@article{Windsor2021,
  author = {Windsor, Colin G. and Astbury, Jack O. and Davidson, James J. and McFadzean, Charles J. R. and Morgan, J. Guy and Wilson, Christopher L. and Humphry-Baker, Samuel A.},
  title = {Tungsten boride shields in a spherical tokamak fusion power plant},
  journal = {Nucl. Fusion}, volume = {61}, pages = {086018}, year = {2021}, doi = {10.1088/1741-4326/ac09ce}}

@article{Windsor2022,
  author = {Windsor, Colin G. and Astbury, Jack O. and Morgan, J. Guy and Wilson, Christopher L. and Humphry-Baker, Samuel A.},
  title = {Activation and transmutation of tungsten boride shields in a spherical tokamak},
  journal = {Nucl. Fusion}, volume = {62}, pages = {036009}, year = {2022}, doi = {10.1088/1741-4326/ac4866}}

@misc{Zagyva2026,
  author = {Zagyva, Tam{\'a}s and Harada, Mashu and Levine, Samara and Humphry-Baker, Samuel},
  title = {Irradiation-induced anisotropic lattice swelling in tungsten borides},
  howpublished = {SSRN preprint 7199280}, year = {2026}, doi = {10.2139/ssrn.7199280}}

@article{YangWirth2022,
  author = {Yang, L. and Wirth, B. D.},
  title = {Energetics of intrinsic point defects and hydrogen in tungsten borides: a first-principles study},
  journal = {Nucl. Fusion}, volume = {62}, pages = {086013}, year = {2022}, doi = {10.1088/1741-4326/ac6e75}}

@article{YangWirth2024a,
  author = {Yang, L. and Wirth, B. D.},
  title = {First-principles study of diffusion of intrinsic point defects in tungsten borides},
  journal = {J. Nucl. Mater.}, volume = {591}, pages = {154931}, year = {2024}, doi = {10.1016/j.jnucmat.2024.154931}}

@article{YangWirth2024b,
  author = {Yang, L. and Wirth, B. D.},
  title = {First-principles study of helium solution and diffusion in tungsten borides},
  journal = {J. Nucl. Mater.}, volume = {598}, pages = {155175}, year = {2024}, doi = {10.1016/j.jnucmat.2024.155175}}

@misc{Bergero2026,
  author = {Bergero, Alexandre and Byggm{\"a}star, Jesper and Granberg, Fredric},
  title = {Machine-learned interatomic potential for sputtering of tungsten-boron surfaces},
  howpublished = {arXiv:2608.13038}, year = {2026}}

@article{Szlachta2014,
  author = {Szlachta, Wojciech J. and Bart{\'o}k, Albert P. and Cs{\'a}nyi, G{\'a}bor},
  title = {Accuracy and transferability of {Gaussian} approximation potential models for tungsten},
  journal = {Phys. Rev. B}, volume = {90}, pages = {104108}, year = {2014}, doi = {10.1103/PhysRevB.90.104108}}

@article{Byggmastar2019,
  author = {Byggm{\"a}star, J. and Hamedani, A. and Nordlund, K. and Djurabekova, F.},
  title = {Machine-learning interatomic potential for radiation damage and defects in tungsten},
  journal = {Phys. Rev. B}, volume = {100}, pages = {144105}, year = {2019}, doi = {10.1103/PhysRevB.100.144105}}

@article{JuslinWirth2013,
  author = {Juslin, N. and Wirth, B. D.},
  title = {Interatomic potentials for simulation of {He} bubble formation in {W}},
  journal = {J. Nucl. Mater.}, volume = {432}, pages = {61--66}, year = {2013}, doi = {10.1016/j.jnucmat.2012.07.023}}

@article{Cusentino2020,
  author = {Cusentino, M. A. and Wood, M. A. and Thompson, A. P.},
  title = {Suppression of helium bubble nucleation in beryllium exposed tungsten surfaces},
  journal = {Nucl. Fusion}, volume = {60}, pages = {126018}, year = {2020}, doi = {10.1088/1741-4326/abb148}}

@article{Tirumala2026,
  author = {Tirumala, Samanyu and Mason, Daniel R. and Shattock, Oliver and Nguyen-Manh, Duc and Hofmann, Felix and Boleininger, Max},
  title = {An empirical potential to simulate helium and hydrogen in irradiated tungsten, applied to a mechanistic model for the energetics of gas-filled voids},
  journal = {J. Phys.: Condens. Matter}, volume = {38}, pages = {075703}, year = {2026}, doi = {10.1088/1361-648X/ae37bc}}

@article{Nordlund2018,
  author = {Nordlund, Kai and Zinkle, Steven J. and Sand, Andrea E. and Granberg, Fredric and Averback, Robert S. and Stoller, Roger E. and Suzudo, Tomoaki and Malerba, Lorenzo and Banhart, Florian and Weber, William J. and Willaime, Francois and Dudarev, Sergei L. and Simeone, David},
  title = {Primary radiation damage: A review of current understanding and models},
  journal = {J. Nucl. Mater.}, volume = {512}, pages = {450--479}, year = {2018}, doi = {10.1016/j.jnucmat.2018.10.027}}

@article{DuffyRutherford2007,
  author = {Duffy, D. M. and Rutherford, A. M.},
  title = {Including the effects of electronic stopping and electron-ion interactions in radiation damage simulations},
  journal = {J. Phys.: Condens. Matter}, volume = {19}, pages = {016207}, year = {2007}, doi = {10.1088/0953-8984/19/1/016207}}

@article{Recoules2006,
  author = {Recoules, V. and Cl{\'e}rouin, J. and Z{\'e}rah, G. and Anglade, P. M. and Mazevet, S.},
  title = {Effect of intense laser irradiation on the lattice stability of semiconductors and metals},
  journal = {Phys. Rev. Lett.}, volume = {96}, pages = {055503}, year = {2006}, doi = {10.1103/PhysRevLett.96.055503}}

@article{Khakshouri2008,
  author = {Khakshouri, S. and Alf{\`e}, D. and Duffy, D. M.},
  title = {Development of an electron-temperature-dependent interatomic potential for molecular dynamics simulation of tungsten under electronic excitation},
  journal = {Phys. Rev. B}, volume = {78}, pages = {224304}, year = {2008}, doi = {10.1103/PhysRevB.78.224304}}

@article{Zhang2020,
  author = {Zhang, Yuzhi and Gao, Chang and Liu, Qianrui and Zhang, Linfeng and Wang, Han and Chen, Mohan},
  title = {Warm dense matter simulation via electron temperature dependent deep potential molecular dynamics},
  journal = {Phys. Plasmas}, volume = {27}, pages = {122704}, year = {2020}, doi = {10.1063/5.0023265}}

@article{Lopanitsyna2021,
  author = {Lopanitsyna, Nataliya and Ben Mahmoud, Chiheb and Ceriotti, Michele},
  title = {Finite-temperature materials modeling from the quantum nuclei to the hot electron regime},
  journal = {Phys. Rev. Mater.}, volume = {5}, pages = {043802}, year = {2021}, doi = {10.1103/PhysRevMaterials.5.043802}}

@article{BenMahmoud2022,
  author = {Ben Mahmoud, Chiheb and Grasselli, Federico and Ceriotti, Michele},
  title = {Predicting hot-electron free energies from ground-state data},
  journal = {Phys. Rev. B}, volume = {106}, pages = {L121116}, year = {2022}, doi = {10.1103/PhysRevB.106.L121116}}

@article{Mermin1965,
  author = {Mermin, N. David},
  title = {Thermal properties of the inhomogeneous electron gas},
  journal = {Phys. Rev.}, volume = {137}, pages = {A1441--A1443}, year = {1965}, doi = {10.1103/PhysRev.137.A1441}}

@article{Lejaeghere2016,
  author = {Lejaeghere, Kurt and Bihlmayer, Gustav and Bj{\"o}rkman, Torbj{\"o}rn and Blaha, Peter and Bl{\"u}gel, Stefan and Blum, Volker and others},
  title = {Reproducibility in density functional theory calculations of solids},
  journal = {Science}, volume = {351}, pages = {aad3000}, year = {2016}, doi = {10.1126/science.aad3000}}

@article{Bosoni2024,
  author = {Bosoni, Emanuele and Beal, Louis and Bercx, Marnik and Blaha, Peter and Bl{\"u}gel, Stefan and Br{\"o}der, Jens and others},
  title = {How to verify the precision of density-functional-theory implementations via reproducible and universal workflows},
  journal = {Nat. Rev. Phys.}, volume = {6}, pages = {45--58}, year = {2024}, doi = {10.1038/s42254-023-00655-3}}

@article{Kuhne2020,
  author = {K{\"u}hne, Thomas D. and Iannuzzi, Marcella and Del Ben, Mauro and Rybkin, Vladimir V. and Seewald, Patrick and Stein, Frederick and others},
  title = {{CP2K}: An electronic structure and molecular dynamics software package - {Quickstep}: Efficient and accurate electronic structure calculations},
  journal = {J. Chem. Phys.}, volume = {152}, pages = {194103}, year = {2020}, doi = {10.1063/5.0007045}}

@article{VandeVondele2005,
  author = {VandeVondele, Joost and Krack, Matthias and Mohamed, Fawzi and Parrinello, Michele and Chassaing, Thomas and Hutter, J{\"u}rg},
  title = {Quickstep: Fast and accurate density functional calculations using a mixed {Gaussian} and plane waves approach},
  journal = {Comput. Phys. Commun.}, volume = {167}, pages = {103--128}, year = {2005}, doi = {10.1016/j.cpc.2004.12.014}}

@article{Lippert1997,
  author = {Lippert, Gerald and Hutter, J{\"u}rg and Parrinello, Michele},
  title = {A hybrid {Gaussian} and plane wave density functional scheme},
  journal = {Mol. Phys.}, volume = {92}, pages = {477--487}, year = {1997}, doi = {10.1080/002689797170220}}

@article{Goedecker1996,
  author = {Goedecker, S. and Teter, M. and Hutter, J.},
  title = {Separable dual-space {Gaussian} pseudopotentials},
  journal = {Phys. Rev. B}, volume = {54}, pages = {1703--1710}, year = {1996}, doi = {10.1103/PhysRevB.54.1703}}

@article{Hartwigsen1998,
  author = {Hartwigsen, C. and Goedecker, S. and Hutter, J.},
  title = {Relativistic separable dual-space {Gaussian} pseudopotentials from {H} to {Rn}},
  journal = {Phys. Rev. B}, volume = {58}, pages = {3641--3662}, year = {1998}, doi = {10.1103/PhysRevB.58.3641}}

@article{Krack2005,
  author = {Krack, M.},
  title = {Pseudopotentials for {H} to {Kr} optimized for gradient-corrected exchange-correlation functionals},
  journal = {Theor. Chem. Acc.}, volume = {114}, pages = {145--152}, year = {2005}, doi = {10.1007/s00214-005-0655-y}}

@article{VandeVondele2007,
  author = {VandeVondele, Joost and Hutter, J{\"u}rg},
  title = {{Gaussian} basis sets for accurate calculations on molecular systems in gas and condensed phases},
  journal = {J. Chem. Phys.}, volume = {127}, pages = {114105}, year = {2007}, doi = {10.1063/1.2770708}}

@article{YeBerkelbach2022,
  author = {Ye, Hong-Zhou and Berkelbach, Timothy C.},
  title = {Correlation-consistent {Gaussian} basis sets for solids made simple},
  journal = {J. Chem. Theory Comput.}, volume = {18}, pages = {1595--1606}, year = {2022}, doi = {10.1021/acs.jctc.1c01245}}

@article{Giannozzi2009,
  author = {Giannozzi, Paolo and Baroni, Stefano and Bonini, Nicola and Calandra, Matteo and Car, Roberto and Cavazzoni, Carlo and others},
  title = {{QUANTUM ESPRESSO}: a modular and open-source software project for quantum simulations of materials},
  journal = {J. Phys.: Condens. Matter}, volume = {21}, pages = {395502}, year = {2009}, doi = {10.1088/0953-8984/21/39/395502}}

@article{Giannozzi2017,
  author = {Giannozzi, P. and Andreussi, O. and Brumme, T. and Bunau, O. and Buongiorno Nardelli, M. and Calandra, M. and others},
  title = {Advanced capabilities for materials modelling with {Quantum ESPRESSO}},
  journal = {J. Phys.: Condens. Matter}, volume = {29}, pages = {465901}, year = {2017}, doi = {10.1088/1361-648X/aa8f79}}

@article{vanSetten2018,
  author = {van Setten, M. J. and Giantomassi, M. and Bousquet, E. and Verstraete, M. J. and Hamann, D. R. and Gonze, X. and Rignanese, G.-M.},
  title = {The {PseudoDojo}: Training and grading a 85 element optimized norm-conserving pseudopotential table},
  journal = {Comput. Phys. Commun.}, volume = {226}, pages = {39--54}, year = {2018}, doi = {10.1016/j.cpc.2018.01.012}}

@article{Hamann2013,
  author = {Hamann, D. R.},
  title = {Optimized norm-conserving {Vanderbilt} pseudopotentials},
  journal = {Phys. Rev. B}, volume = {88}, pages = {085117}, year = {2013}, doi = {10.1103/PhysRevB.88.085117}}

@article{Perdew1996,
  author = {Perdew, John P. and Burke, Kieron and Ernzerhof, Matthias},
  title = {Generalized gradient approximation made simple},
  journal = {Phys. Rev. Lett.}, volume = {77}, pages = {3865--3868}, year = {1996}, doi = {10.1103/PhysRevLett.77.3865}}

@article{BecquartDomain2006,
  author = {Becquart, Charlotte S. and Domain, Christophe},
  title = {Migration energy of {He} in {W} revisited by ab initio calculations},
  journal = {Phys. Rev. Lett.}, volume = {97}, pages = {196402}, year = {2006}, doi = {10.1103/PhysRevLett.97.196402}}

@article{Jain2013,
  author = {Jain, Anubhav and Ong, Shyue Ping and Hautier, Geoffroy and Chen, Wei and Richards, William Davidson and Dacek, Stephen and Cholia, Shreyas and Gunter, Dan and Skinner, David and Ceder, Gerbrand and Persson, Kristin A.},
  title = {Commentary: The {Materials Project}: A materials genome approach to accelerating materials innovation},
  journal = {APL Mater.}, volume = {1}, pages = {011002}, year = {2013}, doi = {10.1063/1.4812323}}

@article{Schmidt2023,
  author = {Schmidt, Jonathan and Hoffmann, Noah and Wang, Hai-Chen and Borlido, Pedro and Carri{\c{c}}o, Pedro J. M. A. and Cerqueira, Tiago F. T. and Botti, Silvana and Marques, Miguel A. L.},
  title = {Machine-learning-assisted determination of the global zero-temperature phase diagram of materials},
  journal = {Adv. Mater.}, volume = {35}, pages = {2210788}, year = {2023}, doi = {10.1002/adma.202210788}}

@article{MonkhorstPack1976,
  author = {Monkhorst, Hendrik J. and Pack, James D.},
  title = {Special points for {Brillouin}-zone integrations},
  journal = {Phys. Rev. B}, volume = {13}, pages = {5188--5192}, year = {1976}, doi = {10.1103/PhysRevB.13.5188}}

@article{Birch1947,
  author = {Birch, Francis},
  title = {Finite elastic strain of cubic crystals},
  journal = {Phys. Rev.}, volume = {71}, pages = {809--824}, year = {1947}, doi = {10.1103/PhysRev.71.809}}

@article{Featherston1963,
  author = {Featherston, F. H. and Neighbours, J. R.},
  title = {Elastic constants of tantalum, tungsten, and molybdenum},
  journal = {Phys. Rev.}, volume = {130}, pages = {1324--1333}, year = {1963}, doi = {10.1103/PhysRev.130.1324}}

@article{Lei2018,
  author = {Lei, Jialin and Yeung, Michael T. and Robinson, Paul J. and Mohammadi, Reza and Turner, Christopher L. and Yan, Jinyuan and Kavner, Abby and Alexandrova, Anastassia N. and Kaner, Richard B. and Tolbert, Sarah H.},
  title = {Understanding how bonding controls strength anisotropy in hard materials by comparing the high-pressure behavior of orthorhombic and tetragonal tungsten monoboride},
  journal = {J. Phys. Chem. C}, volume = {122}, pages = {5647--5656}, year = {2018}, doi = {10.1021/acs.jpcc.7b11478}}

@article{Frotscher2007,
  author = {Frotscher, Michael and Klein, Wilhelm and Bauer, Joseph and Fang, Chang-Ming and Halet, Jean-Fran{\c{c}}ois and Senyshyn, Anatoliy and Baehtz, Carsten and Albert, Barbara},
  title = {{M$_2$B$_5$} or {M$_2$B$_4$}? {A} reinvestigation of the {Mo/B} and {W/B} system},
  journal = {Z. Anorg. Allg. Chem.}, volume = {633}, pages = {2626--2630}, year = {2007}, doi = {10.1002/zaac.200700376}}

@article{Havinga1972,
  author = {Havinga, E. E. and Damsma, H. and Hokkeling, P.},
  title = {Compounds and pseudo-binary alloys with the {CuAl$_2$} ({C16})-type structure {I}. {Preparation} and {X}-ray results},
  journal = {J. Less-Common Met.}, volume = {27}, pages = {169--186}, year = {1972}, doi = {10.1016/0022-5088(72)90028-8}}

@misc{SM,
  note = {See Supplemental Material at [URL will be inserted by the publisher] for the convergence tests, the details of the configurations and of the molecular dynamics, and the full results of the checks of the labels}
}

@article{AzadiFe2024,
  author = {Azadi, S. and Wark, J. S. and Vinko, S. M.},
  title = {Nonthermal solid-solid phase transition in ferromagnetic iron},
  journal = {Phys. Rev. B}, volume = {110}, pages = {214434}, year = {2024}, doi = {10.1103/PhysRevB.110.214434}}

@article{AzadiAu2025,
  author = {Azadi, S. and Wark, J. S. and Vinko, S. M.},
  title = {Lattice stability of ultrafast-heated gold},
  journal = {Sci. Rep.}, volume = {15}, pages = {5350}, year = {2025}, doi = {10.1038/s41598-025-89470-7}}

@article{AzadiMetals2026,
  author = {Azadi, S. and Vinko, S. M. and Principi, A. and K{\"u}hne, T. D. and Bahramy, M. S.},
  title = {Electronic-entropy-driven solid-solid phase transitions in elemental metals},
  journal = {Phys. Rev. Mater.}, volume = {10}, pages = {045001}, year = {2026}, doi = {10.1103/nzv9-dskm}}

@article{AzadiCompression2026,
  author = {Azadi, S. and Vinko, S. M. and Principi, A. and K{\"u}hne, T. D. and Bahramy, M. S.},
  title = {From entropy to compression: Competing thermodynamic drivers of structural transitions in transition metals},
  journal = {Phys. Rev. Res.}, volume = {8}, pages = {043154}, year = {2026}, doi = {10.1103/918j-rz63}}

@article{AzadiMn2026,
  author = {Azadi, S. and Vinko, S. M. and Principi, A. and K{\"u}hne, T. D. and Bahramy, M. S.},
  title = {Electronic-entropy-driven solid--solid phase transitions at constant density in {Mn}},
  journal = {Matter Radiat. Extremes}, volume = {12}, pages = {017606}, year = {2026}, doi = {10.1063/5.0359848}}

\end{document}